\documentclass[11pt]{article}

\usepackage[a4paper,margin=2.5cm]{geometry}
\usepackage[T1]{fontenc}
\usepackage{microtype}
\usepackage{setspace}

\usepackage{amsmath}
\usepackage{amssymb}

\usepackage{graphicx}
\usepackage{placeins}
\usepackage{caption}
\usepackage{xcolor}
\usepackage{pdflscape}

\usepackage{booktabs}
\usepackage{multirow}
\usepackage{array}
\usepackage{tabularx}
\usepackage{ragged2e}

\usepackage{authblk}
\usepackage[numbers,sort&compress]{natbib}
\usepackage[hidelinks]{hyperref}

\begin{document}

\title{CHARMER: A hierarchical framework for physical and
statistical harmonization of radiomic biomarkers across CT and MRI}

\author[1,2]{David Corral Fontecha}
\author[3,4,5,6]{Juan Miranda Bautista}
\author[3,4,5,6]{Pablo Menéndez Fernández-Miranda\textsuperscript{*}}
\author[7]{Lucía Santalla-Martínez}
\author[8]{Lara Lloret Iglesias}
\author[6,9]{José A. Vega}

\affil[1]{Department of Radiology, Complejo Asistencial
Universitario de León, León, Spain}

\affil[2]{ALBA Research Group, Instituto de Investigación
Biosanitaria de León (IBIOLEÓN), Complejo Asistencial
Universitario de León, 24008 León, Spain}

\affil[3]{Department of Radiology, Hospital Universitario
Rey Juan Carlos, Móstoles, Madrid, Spain}

\affil[4]{Health Research Institute of the Jiménez Díaz
Foundation, IIS-FJD, Madrid, Spain}

\affil[5]{Department of Physical Therapy, Occupational
Therapy, Rehabilitation and Physical Medicine,
Rey Juan Carlos University, Madrid, Spain}

\affil[6]{Department of Morphology and Cell Biology,
Grupo SINPOS, Universidad de Oviedo, Oviedo, Spain}

\affil[7]{Hospital Universitario Central de Asturias
(HUCA), Oviedo, Spain}

\affil[8]{Advanced Computing and e-Science Group,
IFCA-CSIC, Santander, Spain}

\affil[9]{Facultad de Ciencias de la Salud,
Universidad Autónoma de Chile, Providencia-Santiago, Chile}

\date{}

\maketitle

\begin{center}
\small
*Corresponding author: Pablo Menéndez Fernández-Miranda\\
\texttt{pablo.mfernandez@urjc.es}
\end{center}

\begin{abstract}

\textbf{Background:} Radiomic harmonization strategies are often evaluated independently despite addressing complementary sources of non-biological variability. We developed CHARMER (Cascaded Hierarchical Alignment of Radiomic Markers for Enhanced Reproducibility) to investigate the combined effects of physical and statistical harmonization on feature stability and predictive performance.

\textbf{Methods:} Four harmonization layers were investigated: geometry handling, voxel volume normalization (VVN), intensity normalization and ComBat. Twenty-four computed tomography (CT) and 16 magnetic resonance imaging (MRI) configurations were evaluated using 673 pulmonary nodules and 208 breast cancer cases, respectively. Feature agreement, machine learning performance and incremental layer contributions were assessed, with external validation in 46 CT and 63 MRI cases.

\textbf{Results:} In CT, fake-isotropic preprocessing (FK) combined with VVN, z-score normalization and ComBat achieved the highest area under the receiver operating characteristic curve (AUC, 0.809). FK combined with VVN and z-score normalization outperformed matched resampling-based configurations across all 38 comparisons (mean AUC difference, 0.054). Exploratory paired bootstrap analysis supported this advantage ($p=0.012$), whereas improvement over the strongest native baseline was not significant ($p=0.477$). Geometry handling and ComBat showed higher feature agreement than VVN/z-score transformations. In MRI, isotropic resampling with ComBat achieved the highest AUC (0.721), with negligible differences attributable to VVN (0.0003--0.0006). External AUCs decreased to 0.605 and 0.426 for the selected CT and MRI configurations, respectively.

\textbf{Conclusion:} Radiomic harmonization depends on interactions between complementary preprocessing layers. Their benefits may depend on cohort-specific geometric variability, emphasizing the importance of tailored harmonization and independent validation.

\end{abstract}


\noindent\textbf{Keywords:} Radiomics; Harmonization; Reproducibility; Computed tomography; Magnetic resonance imaging.

\vspace{1em}


\section*{Key points}

\begin{itemize}

\item CHARMER systematically evaluates the combined effects of four complementary physical and statistical radiomic harmonization layers.

\item In CT, FK combined with VVN and z-score normalization consistently outperformed conventional resampling, whereas VVN provided negligible additional predictive benefit in MRI.

\item \textbf{Relevance statement:} Assessing cohort-specific geometric variability and interactions between harmonization strategies may support more informed preprocessing decisions for quantitative imaging biomarkers.

\end{itemize}

\vspace{1.5em}


\section*{Abbreviations}

\noindent\textbf{AUC}: Area under the receiver operating characteristic curve; \textbf{CHARMER}: Cascaded Hierarchical Alignment of Radiomic Markers for Enhanced Reproducibility; \textbf{CI}: Confidence interval; \textbf{CT}: Computed tomography; \textbf{FDR}: False discovery rate; \textbf{FK}: Fake-isotropic geometry; \textbf{GLCM}: Gray-level co-occurrence matrix; \textbf{GLDM}: Gray-level dependence matrix; \textbf{GLRLM}: Gray-level run-length matrix; \textbf{GLSZM}: Gray-level size zone matrix; \textbf{HU}: Hounsfield units; \textbf{IBSI}: Image Biomarker Standardisation Initiative; \textbf{ICC}: Intraclass correlation coefficient; \textbf{LIDC-IDRI}: Lung Image Database Consortium and Image Database Resource Initiative; \textbf{LR}: Logistic regression; \textbf{MLP}: Multilayer perceptron; \textbf{MRI}: Magnetic resonance imaging; \textbf{NGTDM}: Neighbouring gray-tone difference matrix; \textbf{NR}: No resampling; \textbf{pCR}: Pathological complete response; \textbf{rMAD}: Relative median absolute deviation; \textbf{ROC}: Receiver operating characteristic; \textbf{RS}: Resampling; \textbf{VS}: Voxel-spacing-aware extraction; \textbf{VVN}: Voxel volume normalization; \textbf{wCV}: Within-subject coefficient of variation; \textbf{XGB}: Extreme gradient boosting.

\vspace{1em}

\section{Introduction}

Radiomics enables the extraction of quantitative imaging biomarkers
for diagnosis, prognosis, treatment response prediction and precision
oncology \cite{Aerts2014,Lambin2017,Mayerhoefer2020}.
Despite standardized feature definitions through the Image Biomarker
Standardisation Initiative (IBSI) and open-source implementations
such as PyRadiomics \cite{vanGriethuysen2017,Zwanenburg2020},
clinical translation remains limited by non-biological variability
arising from acquisition protocols, reconstruction algorithms,
scanner vendors and image preprocessing
\cite{Traverso2018,Welch2019,Kozak2023}.

Geometric preprocessing, voxel resampling, intensity normalization,
feature scaling and statistical harmonization methods such as
ComBat have improved radiomic reproducibility under specific
experimental conditions
\cite{Shafiq2017,Berenguer2018,Orlhac2022,DaAno2020}.
However, these strategies are frequently evaluated independently,
despite addressing different sources of variability.
There is currently no consensus regarding their optimal
combination or sequence for obtaining reproducible imaging
biomarkers.

Geometry handling addresses spatial inconsistencies introduced
by anisotropic voxel sampling, intensity normalization reduces
acquisition-dependent signal variability, and ComBat removes
residual feature-domain batch effects while attempting to preserve
biological information \cite{Johnson2007,Fortin2018,Orlhac2022}.
Their effects may therefore be complementary, redundant or
antagonistic, depending on the preprocessing pipeline.
Physical transformations, including geometry handling and voxel
volume normalization (VVN), should be distinguished from
statistical transformations operating on image intensities
or extracted features.

This distinction is particularly relevant across imaging
modalities. Computed tomography (CT) provides standardized
Hounsfield units but remains sensitive to geometric and
reconstruction variability, whereas magnetic resonance imaging
(MRI) lacks standardized intensity units, making intensity
normalization particularly important
\cite{Shinohara2014,Zwanenburg2020,Mayerhoefer2020}.
Consequently, identical harmonization pipelines may not be
equally appropriate across modalities.

In our previous work, incorporating voxel geometry into
neighbourhood-dependent feature computation enabled texture
extraction directly in physical space without modifying native
image intensities, while preserving competitive predictive
performance \cite{corralfontecha2026physically}.
A reproducible, backward-compatible PyRadiomics implementation
provided the computational foundation for this approach
\cite{corralfontecha2026voxelspacing}.
However, voxel geometry represents only one component of
the broader harmonization problem.

The present study introduces \textbf{CHARMER}
(\textbf{C}ascaded \textbf{H}ierarchical \textbf{A}lignment
of \textbf{R}adiomic \textbf{M}arkers for \textbf{E}nhanced
\textbf{R}eproducibility), a hierarchical framework integrating
geometry handling, VVN, modality-specific intensity normalization
and feature-domain harmonization using ComBat.
We hypothesized that radiomic feature stability and predictive
performance depend on the combination of complementary
harmonization layers rather than isolated preprocessing choices.
CHARMER systematically evaluates their incremental and combined
effects across CT and MRI using a consistent statistical and
machine learning framework, with independent held-out testing
and external validation (Fig.~\ref{fig:CHARMER}).
\clearpage

\begin{landscape}

\begin{figure}[!p]
\centering

\includegraphics[
    width=\linewidth,
    height=0.72\textheight,
    keepaspectratio
]{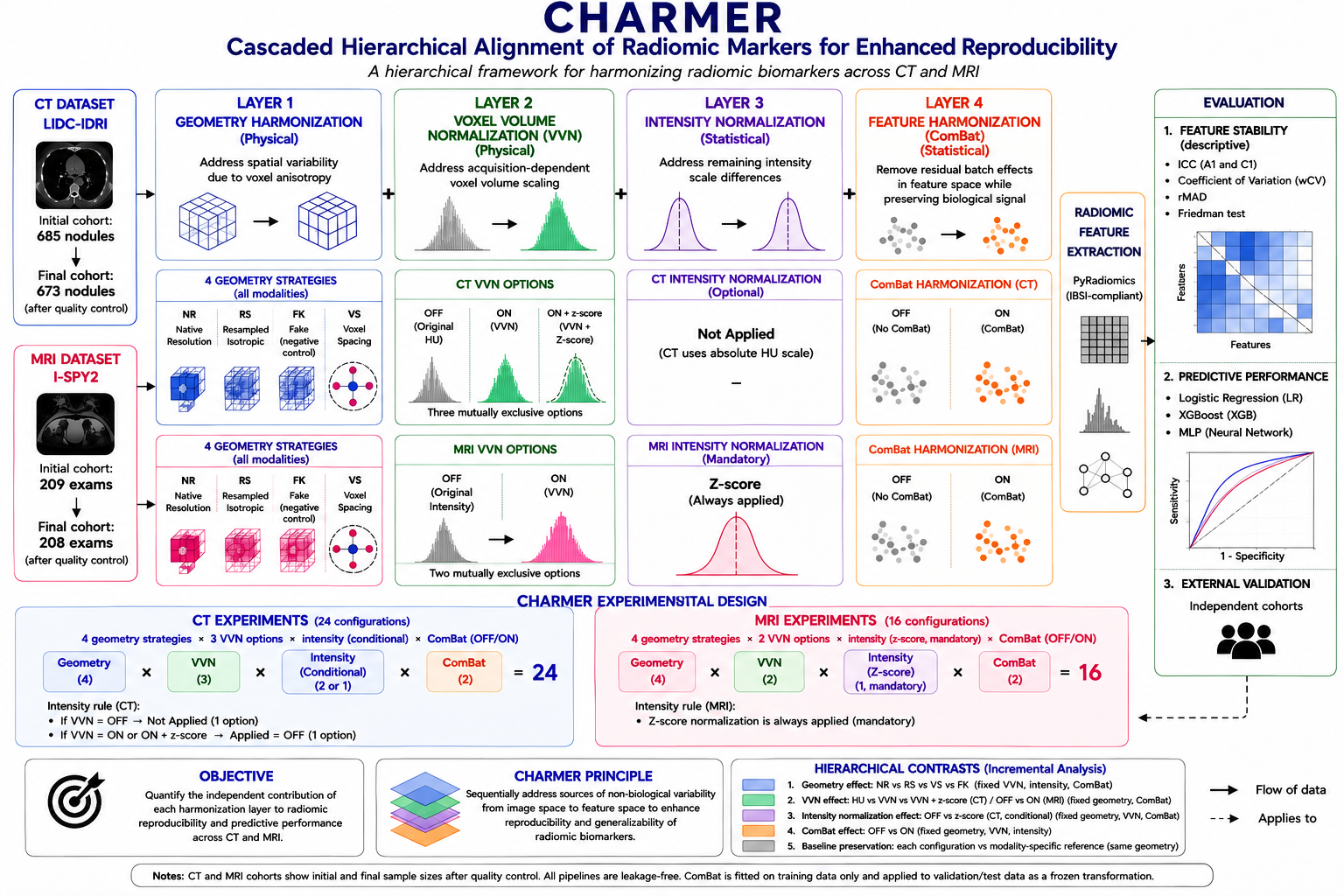}

\caption{
Overview of the proposed \textbf{CHARMER}
(\textbf{C}ascaded \textbf{H}ierarchical
\textbf{A}lignment of \textbf{R}adiomic
\textbf{M}arkers for \textbf{E}nhanced
\textbf{R}eproducibility) framework.
CHARMER decomposes radiomic harmonization into four
sequential layers comprising two physical harmonization
stages (geometry handling and Voxel Volume Normalization,
VVN) followed by two statistical harmonization stages
(intensity normalization and feature-domain harmonization
using ComBat).
The complete experimental design generates 24 harmonization
configurations for CT and 16 configurations for MRI,
all evaluated under a consistent radiomic and machine
learning pipeline.
The framework further quantifies the contribution of
each harmonization layer to feature stability,
predictive performance and external validation.
}

\label{fig:CHARMER}

\end{figure}

\clearpage

\end{landscape}

\section{Material and methods}

This retrospective study was approved for the institutional cohorts by the Clinical Research Ethics Committee of León (approval numbers 23155 and 23186), which waived the requirement for informed consent. All procedures complied with relevant institutional guidelines and applicable regulations. The publicly available LIDC-IDRI and I-SPY2 datasets were accessed in accordance with their respective data-use conditions.

\subsection{The CHARMER harmonization strategy}

CHARMER organizes radiomic harmonization into four sequential layers addressing complementary sources of non-biological variability (Fig.~\ref{fig:CHARMER}). The first two layers perform physical harmonization: geometry handling and voxel volume normalization (VVN). Four geometry strategies were evaluated: native non-resampled extraction (NR), conventional isotropic resampling (RS), voxel-spacing-aware extraction (VS), and fake-isotropic preprocessing (FK), which modifies voxel spacing metadata without altering the underlying image array. The remaining layers perform statistical harmonization through modality-specific intensity normalization and post-extraction feature-domain harmonization using ComBat.

\subsection{Study cohorts}

The internal CT cohort was obtained from the publicly available Lung Image Database Consortium and Image Database Resource Initiative (LIDC-IDRI) dataset~\cite{armato2011lung}. Radiologist-assigned malignancy scores of 1--2 and 4--5 defined the benign and malignant classes, respectively; indeterminate scores of 3 were excluded. Only volumes with valid spatial metadata and compatible axial orientation were included. The final cohort comprised 673 pulmonary nodules (294 benign and 379 malignant), with one representative lesion per patient. When multiple eligible annotations were available, the annotation with the largest reported diameter was selected.

Binary segmentation masks were mapped to the reference CT geometry using nearest-neighbour interpolation, and consensus masks were generated using a voxel-wise agreement threshold of 0.5. Individual reader-level malignancy assessments and the original rating aggregation procedure could not be retrospectively verified.

The internal MRI cohort was obtained from the publicly available I-SPY2 trial through The Cancer Imaging Archive (TCIA)~\cite{li2022ispy2}. Baseline pretreatment examinations (T0) were selected, using the dynamic contrast-enhanced T1-weighted volume acquired approximately 3 minutes after contrast administration. Following quality control, 208 breast cancer cases with known pathological complete response (pCR) status were included. Distributed tumour segmentations were mapped to the reference volumes, reviewed for spatial correspondence and corrected when required. Curated masks are publicly available on Zenodo~\cite{corralfontecha2026ispy2masks}.

Independent institutional cohorts comprised 46 histopathologically confirmed pulmonary nodules (23 benign and 23 malignant) and 63 breast cancer cases (30 pCR and 33 non-pCR). External segmentations were manually performed or corrected by an experienced radiologist.

The imaging cohorts, train--test partitions, segmentation masks and analytical framework were maintained from our previous geometry-aware radiomics study~\cite{corralfontecha2026physically} to ensure methodological comparability. Whereas that study investigated voxel geometry and signal interpolation, the present investigation evaluates the combined effects of physical and statistical harmonization. Additional cohort and preprocessing details are provided in the previous study.

\subsection{Radiomic feature extraction}

Features were extracted using a customized PyRadiomics implementation incorporating voxel-spacing-aware computation and preserving compatibility with conventional extraction~\cite{vanGriethuysen2017,corralfontecha2026voxelspacing}. Feature definitions followed Image Biomarker Standardisation Initiative (IBSI) recommendations whenever applicable~\cite{Zwanenburg2020}.

Original and Gradient image types were selected to preserve physical interpretability. A total of 98 descriptors per image type yielded 196 radiomic features per lesion, including first-order statistics, shape descriptors and texture features derived from GLCM, GLRLM, GLSZM, GLDM and NGTDM matrices. Fixed bin widths were calibrated for each intensity representation following our previous methodology~\cite{corralfontecha2026physically}.

\subsection{Experimental configurations}

VVN incorporates voxel-volume dependence into the intensity representation before feature extraction:

\begin{equation}
I_{\mathrm{VVN}}=\frac{I}{V_{\mathrm{voxel}}},
\end{equation}

where $I$ denotes the original voxel intensity and

\begin{equation}
V_{\mathrm{voxel}}=s_x s_y s_z,
\end{equation}

with $s_x$, $s_y$ and $s_z$ representing voxel spacing along the three spatial dimensions.

For CT, three intensity representations were evaluated: native Hounsfield units (HU), VVN, and VVN followed by z-score normalization. Standalone z-score normalization was not investigated because CT intensities are expressed on a standardized Hounsfield scale. Combining these representations with four geometry strategies and optional ComBat yielded 24 configurations.

For MRI, z-score normalization was mandatory within the investigated framework because MRI lacks standardized intensity units. Normalization was evaluated with and without VVN, yielding 16 configurations across the four geometry strategies and optional ComBat. Intensity normalization employed the PyRadiomics implementation (\texttt{normalize=True}, \texttt{normalizeScale=500}) in both modalities~\cite{corralfontecha2026physically}. Remaining extraction settings were maintained consistently across corresponding configurations.

Parametric empirical Bayes ComBat was implemented using neuroCombat, with scanner manufacturer as the batch variable. Age and sex were included as biological covariates in CT, whereas no additional covariates were included in MRI. ComBat parameters were estimated exclusively from training data and applied without refitting. All evaluation batches were required to have been represented during training.

\subsection{Machine learning and predictive evaluation}

Identical train--test partitions were maintained across configurations within each modality. Feature selection was performed independently for each configuration using development data before inner cross-validation. Feature scaling and ComBat were fitted within the corresponding training partitions, including individual cross-validation folds.

Logistic regression (LR), extreme gradient boosting (XGBoost) and multilayer perceptron (MLP) classifiers were optimized using stratified five-fold cross-validation. Final models were retrained on the complete development cohort and evaluated on the held-out test cohort. Neither held-out nor external data were used for feature selection, hyperparameter optimization or model fitting.

Predictive performance was quantified using the area under the receiver operating characteristic curve (AUC), balanced accuracy, sensitivity, specificity and calibration metrics. External validation covered all 40 configurations without model retraining or feature reselection. Non-ComBat analyses included 46 CT and 63 MRI cases, whereas ComBat analyses included 31 CT and 61 MRI cases with available batch information.

\subsection{Feature stability and incremental contribution analysis}

An ensemble feature-selection framework combined univariate statistical testing, recursive feature elimination, correlation-based filtering and model-based feature importance estimation~\cite{corralfontecha2026physically}. Shape features, diagnostic variables and acquisition metadata were excluded from the primary analysis.

Matched hierarchical contrasts evaluated geometry handling, intensity representation (VVN and z-score normalization), ComBat and baseline preservation while maintaining the remaining preprocessing settings fixed. Feature agreement and ensemble selection were assessed globally and stratified by feature family and image type. Further details of the ensemble feature-selection framework are provided in Supplementary Method S1, while the hierarchical contrast definitions are described in Supplementary Method S2 and illustrated in Supplementary Figure S1.

\subsection{Statistical analysis}

Feature agreement was assessed using absolute-agreement and consistency intraclass correlation coefficients (ICC), Pearson and Spearman correlations, within-subject coefficient of variation (wCV), median absolute difference, signed bias and relative median absolute deviation (rMAD). These metrics quantified agreement between alternative representations of the same lesions rather than test--retest reproducibility.

Global differences between harmonization strategies were evaluated using Friedman tests with Benjamini--Hochberg correction for multiple comparisons whenever appropriate. AUC differences were assessed using 2,000 paired bootstrap resamples stratified by outcome class, applying identical patient resampling indices to both prediction vectors. Confidence intervals were obtained from the 2.5th and 97.5th percentiles of the bootstrap distribution. Two-sided bootstrap probabilities were estimated from the empirical proportions of positive and negative AUC differences, with statistical significance defined as $p<0.05$.

Comparisons involving the highest-performing configurations were exploratory because selection was based on observed held-out test performance. Bootstrap confidence intervals and probabilities therefore quantified uncertainty conditional on the selected models without accounting for model-selection uncertainty.

\section{Results}

\subsection{Study population}

After application of the eligibility criteria and quality control, the final analysis included 673 pulmonary nodules from LIDC-IDRI (294 benign and 379 malignant according to radiologist-assigned scores) and 208 breast MRI examinations from I-SPY2. The independent external cohorts comprised 46 pulmonary nodules (23 benign and 23 malignant) and 63 breast cancer cases (30 pCR and 33 non-pCR).

\subsection{Predictive performance across CHARMER configurations}

\begin{figure}[!htbp]
\centering
\includegraphics[width=\textwidth]{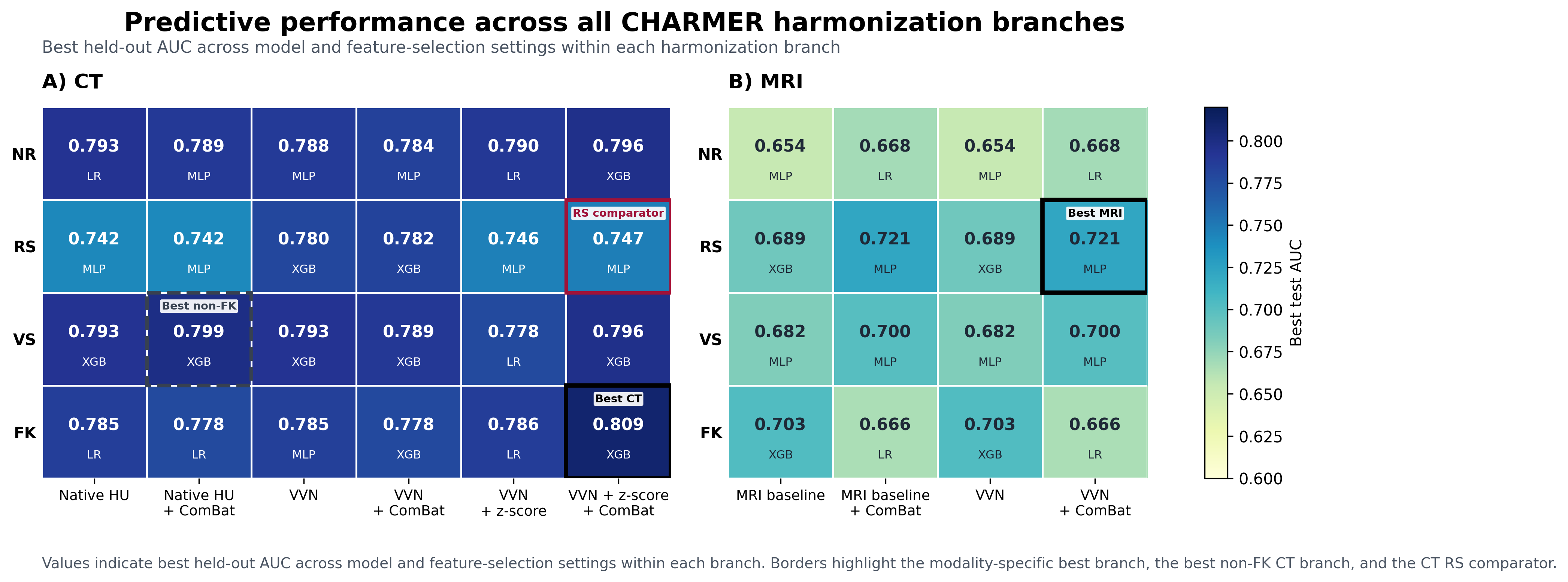}
\caption{Predictive performance across all CHARMER harmonization configurations. Heatmaps show the best held-out AUC obtained within each configuration across all evaluated models and feature-selection strategies. In CT, the highest performance was achieved by FK + VVN + z-score + ComBat, whereas the strongest non-FK configuration was VS + native HU + ComBat. The conventional resampling-based comparator, RS + VVN + z-score + ComBat, is highlighted. In MRI, RS + VVN + ComBat achieved the highest AUC.}
\label{fig:performance_matrix}
\end{figure}

Predictive performance varied across the 24 CT and 16 MRI harmonization configurations (Fig.~\ref{fig:performance_matrix}). In CT, the best configuration was FK + VVN + z-score + ComBat (AUC 0.809), while the strongest non-FK configuration was VS + native HU + ComBat (AUC 0.799). Conventional isotropic resampling showed lower performance, particularly in the VVN + z-score configurations. In MRI, RS + VVN + ComBat achieved the highest AUC (0.721). Table~\ref{tab:best_by_model} summarizes the best-performing configurations for each classifier. Matched MRI configurations with and without VVN showed negligible AUC differences (0.0003--0.0006) when geometry handling, z-score normalization and ComBat status were maintained.

\begin{table}[!htbp]
\centering
\caption{Best-performing CHARMER configuration by modality and classifier.}
\label{tab:best_by_model}
\small
\setlength{\tabcolsep}{4pt}
\renewcommand{\arraystretch}{1.3}
\begin{tabularx}{\textwidth}{ll>{\RaggedRight\arraybackslash}Xccc}
\toprule
Modality & Model & Best configuration & AUC & \shortstack{Balanced\\accuracy} & Brier \\
\midrule
CT & LR & NR + Native HU + ComBat OFF & 0.793 & 0.711 & 0.194 \\
CT & XGBoost & FK + VVN + z-score + ComBat & \textbf{0.809} & 0.719 & 0.187 \\
CT & MLP & FK + VVN + z-score + ComBat & 0.802 & 0.726 & 0.185 \\
\midrule
MRI & LR & RS + VVN & 0.677 & 0.600 & 0.244 \\
MRI & XGBoost & FK + VVN & 0.703 & 0.556 & 0.217 \\
MRI & MLP & RS + VVN + ComBat & \textbf{0.721} & 0.756 & 0.228 \\
\bottomrule
\end{tabularx}
\end{table}

\subsection{Matched comparison with conventional CT resampling}

FK + VVN + z-score outperformed RS + VVN + z-score across all 38 recorded matched comparisons (mean $\Delta$AUC=+0.054; median $\Delta$AUC=+0.046), covering LR, XGBoost and MLP with and without ComBat. These comparisons represented 26 distinct analytical configurations and 12 repeated model outputs across execution series. Because all comparisons used the same held-out cohort, they represent correlated analytical contrasts rather than independent experimental replications.

\begin{figure}[!htbp]
\centering
\includegraphics[width=0.92\textwidth]{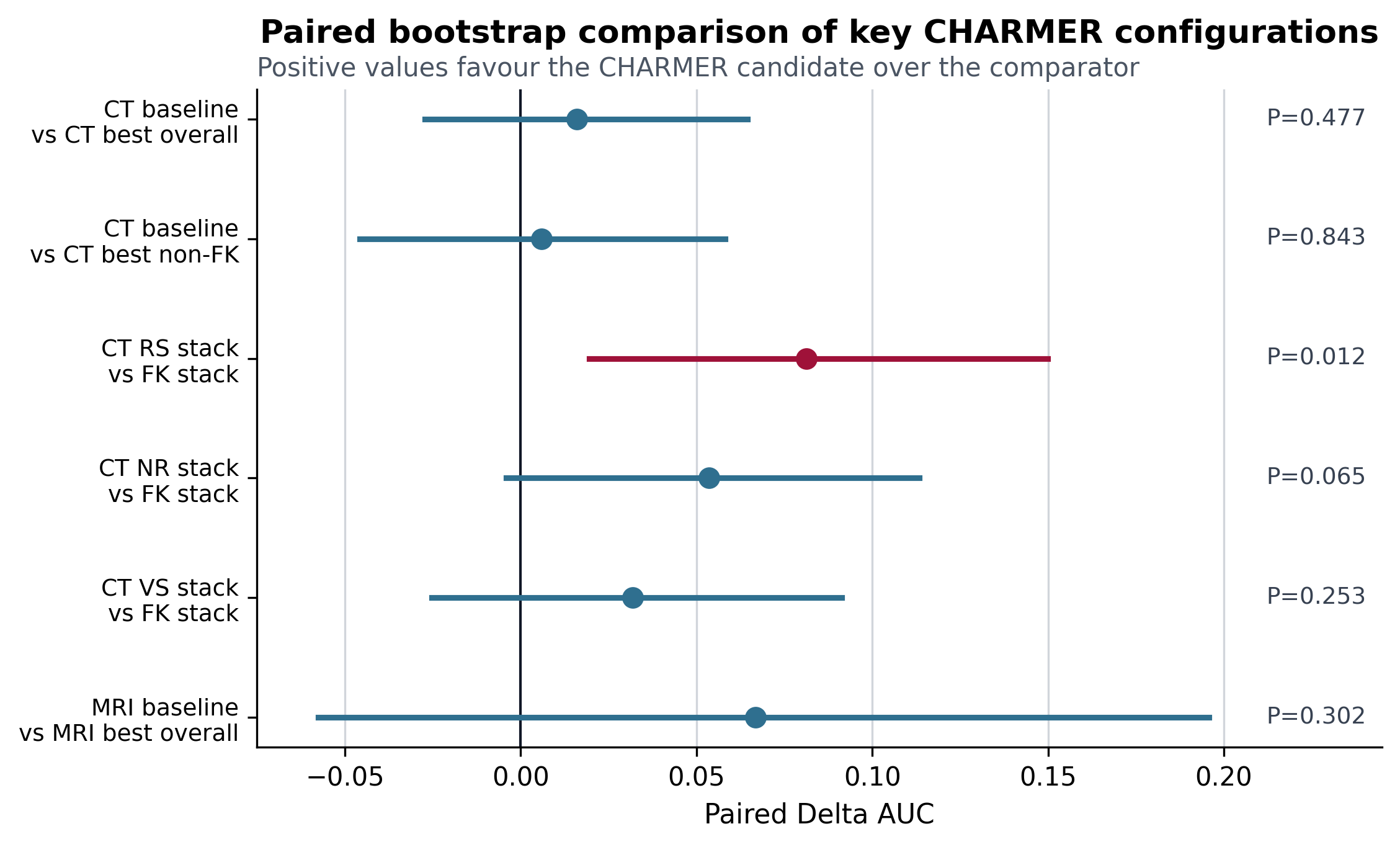}
\caption{Paired bootstrap comparison of key CHARMER configurations. Positive values favour the CHARMER candidate over the comparator. The largest statistically supported improvement was observed for FK + VVN + z-score + ComBat compared with the corresponding RS + VVN + z-score + ComBat configuration.}
\label{fig:paired_auc_bootstrap}
\end{figure}

Exploratory paired bootstrap analysis showed a higher AUC for FK + VVN + z-score + ComBat than for its matched RS-based comparator ($\Delta$AUC=+0.081; 95\% CI, +0.020 to +0.150; $p=0.012$). The improvement over the strongest native-HU baseline without ComBat was smaller and not statistically significant ($\Delta$AUC=+0.016; 95\% CI, $-0.027$ to +0.064; $p=0.477$) (Fig.~\ref{fig:paired_auc_bootstrap}).

\subsection{Incremental contribution of the CT harmonization layers}

\begin{figure}[!htbp]
\centering
\includegraphics[width=0.90\textwidth]{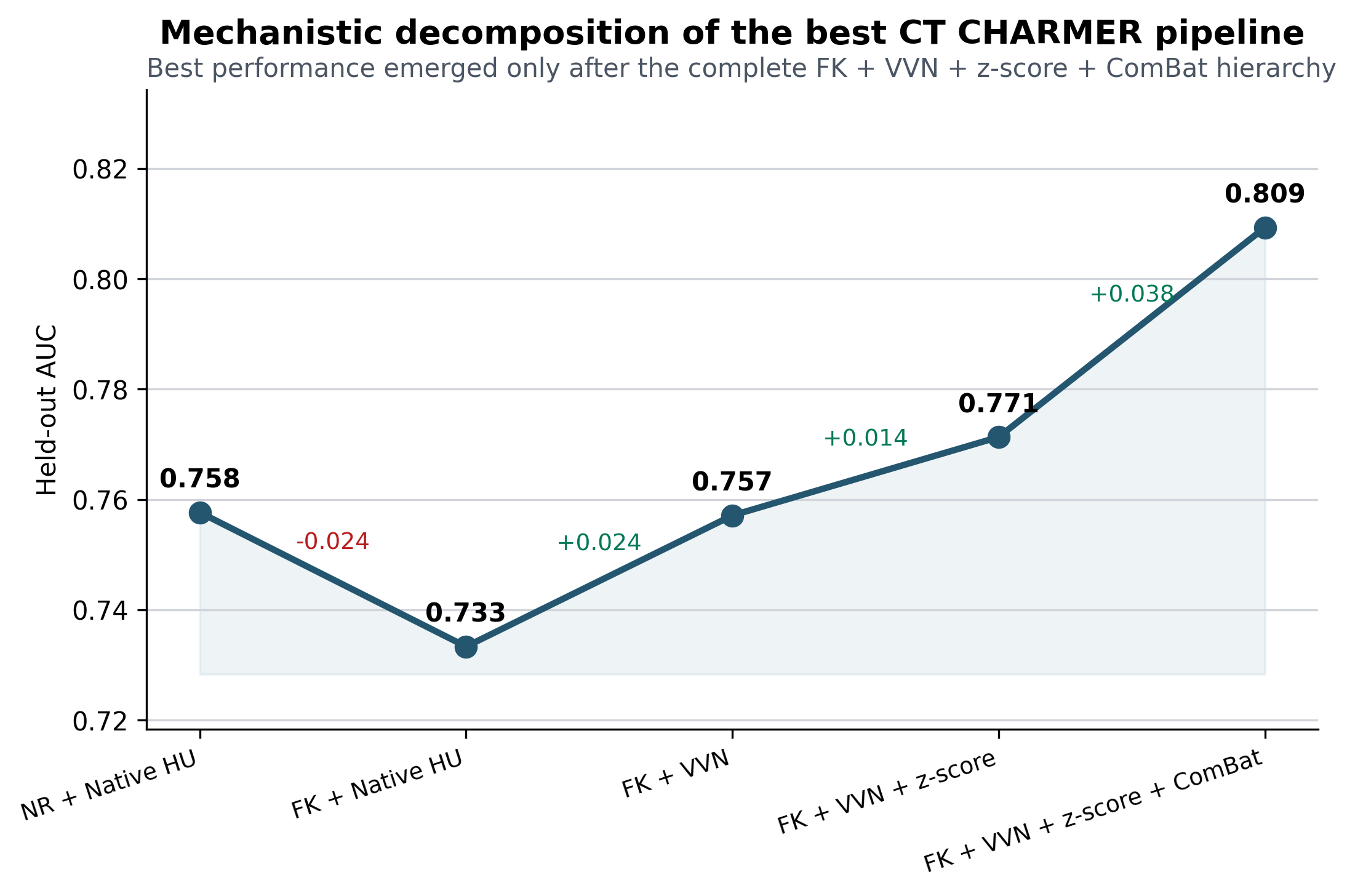}
\caption{Mechanistic decomposition of the best CT CHARMER pipeline. FK geometry alone reduced performance relative to native geometry, whereas the complete FK + VVN + z-score + ComBat hierarchy produced the highest AUC.}
\label{fig:ct_mechanistic_decomposition}
\end{figure}

Within the decomposition of the best CT configuration, replacing NR with FK while maintaining native HU and ComBat OFF reduced AUC from 0.758 to 0.733. Adding VVN restored AUC to 0.757, subsequent z-score normalization increased AUC to 0.771, and ComBat further increased AUC to 0.809 (Fig.~\ref{fig:ct_mechanistic_decomposition}).

\subsection{Layer-wise predictive effects and feature stability}

Conventional resampling reduced CT predictive performance relative to native extraction (mean $\Delta$AUC=$-0.038$), whereas VS and FK showed near-neutral average effects. VVN alone was not beneficial on average, but subsequent z-score normalization improved AUC in 67.1\% of paired comparisons. ComBat produced smaller average AUC changes but was associated with lower mean Brier scores.

\begin{figure}[!htbp]
\centering
\includegraphics[width=\textwidth]{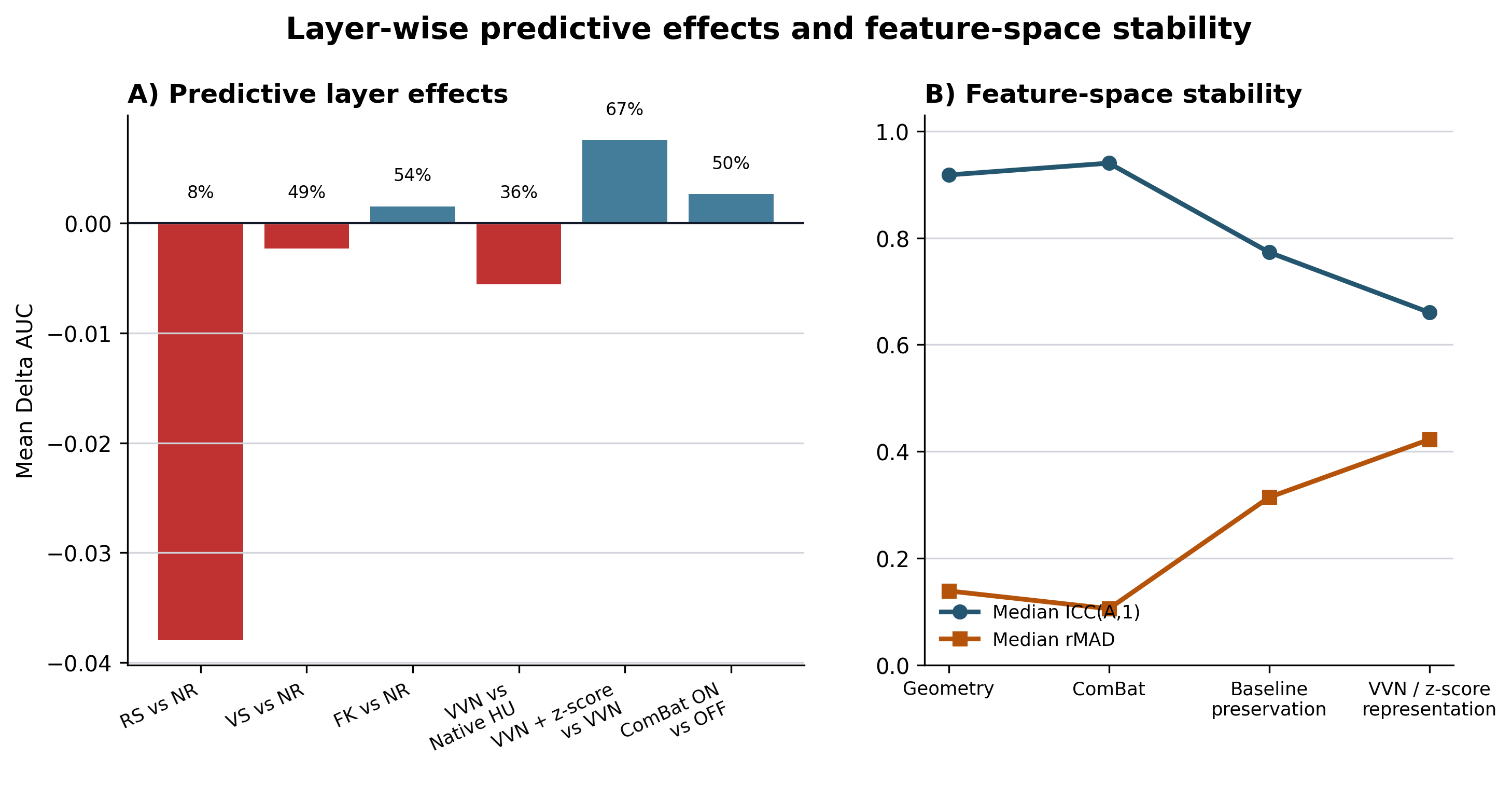}
\caption{Layer-wise predictive effects and feature-space stability. Conventional resampling reduced CT predictive performance, whereas VVN followed by z-score normalization improved most paired comparisons. Geometry handling and ComBat showed higher feature agreement, while VVN/z-score produced the largest feature displacement.}
\label{fig:layer_effects}
\end{figure}

Geometry handling and ComBat showed relatively high feature agreement, with median ICC(A,1) values of 0.918 and 0.940, respectively. VVN/z-score produced the largest feature displacement (median ICC(A,1)=0.660; median rMAD=0.423) (Fig.~\ref{fig:layer_effects}).

\subsection{Feature-family analysis}

\begin{figure}[!htbp]
\centering
\includegraphics[width=\textwidth]{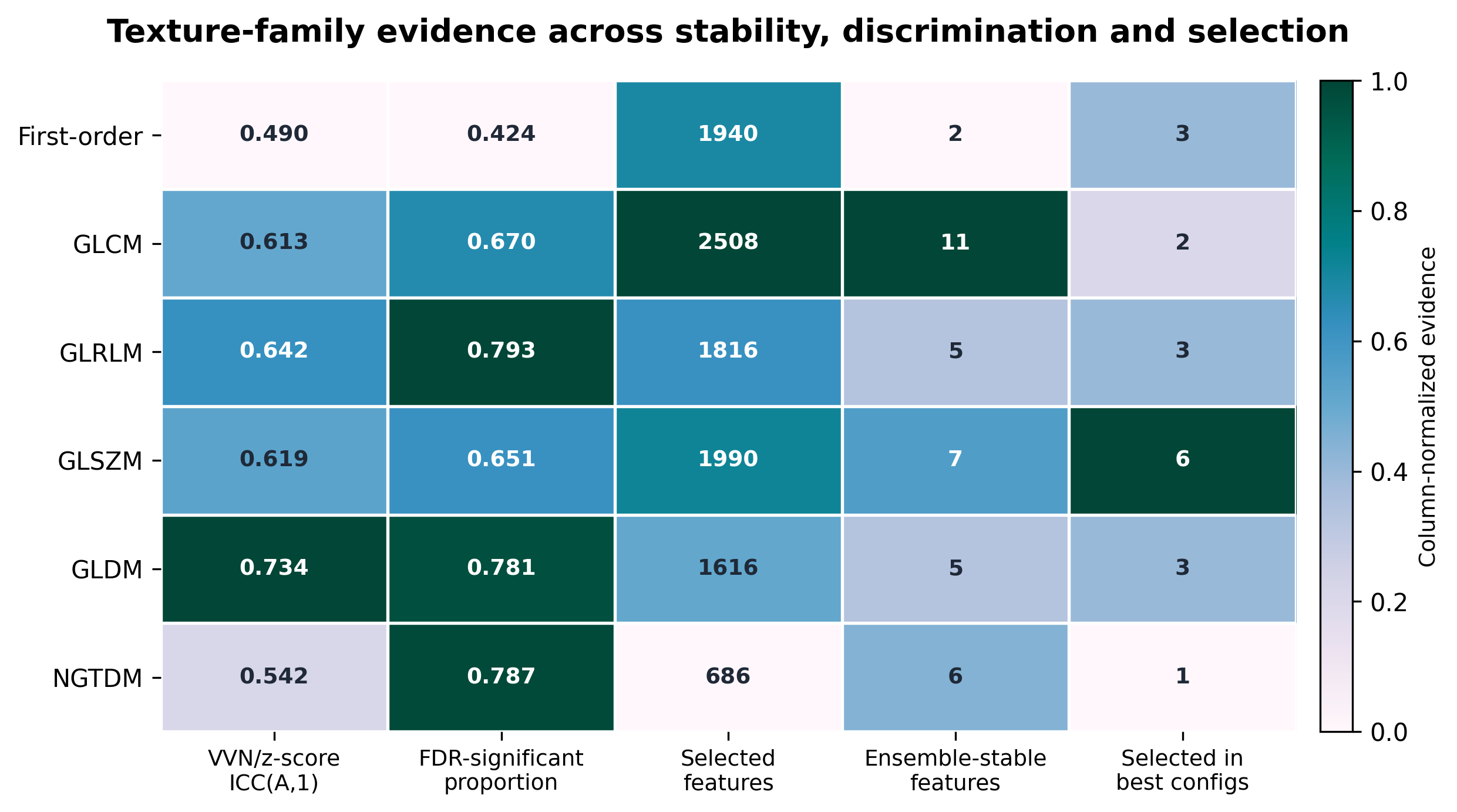}
\caption{Texture-family evidence across feature stability, statistical discrimination and ensemble selection. GLCM showed the highest selection frequency, GLRLM the highest proportion of statistically significant features, and GLDM the highest stability under the VVN/z-score representation axis.}
\label{fig:texture_family_evidence}
\end{figure}

GLCM features showed the highest overall selection frequency and the largest number of ensemble-stable biomarkers. GLRLM achieved the highest proportion of statistically significant features after multiple-testing correction, whereas GLDM showed the greatest stability under the VVN/z-score representation. GLSZM features remained consistently represented among the best-performing configurations. Gradient-derived biomarkers were selected almost as frequently as original-image features but showed lower stability under VVN-related representation changes (Fig.~\ref{fig:texture_family_evidence}).

\subsection{External validation}

External evaluation covered all 24 CT and 16 MRI configurations. Non-ComBat analyses included 46 CT and 63 MRI cases, whereas ComBat analyses included 31 CT and 61 MRI cases because of incomplete batch information.

In CT, the internally selected FK + VVN + z-score + ComBat configuration achieved an external AUC of 0.605, compared with 0.452 for its matched RS-based comparator in the same 31 patients. The strongest native-HU baseline achieved an external AUC of 0.618 in the 46-patient non-ComBat cohort, while VS + native HU + ComBat achieved an AUC of 0.610 in 31 patients.

In MRI, the internally selected RS + VVN + ComBat configuration achieved an external AUC of 0.426 in 61 patients. External predictive performance was substantially lower than internal estimates in both modalities. Comparisons between ComBat ON and OFF involved different patient subsets.

\section{Discussion}

The present study introduces CHARMER as a hierarchical framework integrating complementary physical and statistical harmonization layers. Predictive performance and feature stability depended on the complete preprocessing configuration rather than isolated operations. In CT, FK + VVN + z-score consistently outperformed the corresponding conventional resampling-based representation, with the highest AUC achieved after incorporating ComBat.

The most informative finding was the consistent advantage over interpolation-based harmonization rather than the modest, statistically non-significant improvement over the strongest native-HU baseline. Exploratory paired bootstrap analysis supported the advantage of FK + VVN + z-score + ComBat over its RS-based comparator. CHARMER therefore provides evidence that alternative physical--statistical representations can outperform conventional resampling without necessarily improving upon every native baseline.

The incremental decomposition further demonstrated that FK alone reduced predictive performance, whereas adding VVN, z-score normalization and ComBat progressively improved AUC. FK should therefore be interpreted as an experimental metadata-standardized representation rather than an isolated clinical preprocessing recommendation. Geometry handling and ComBat largely preserved radiomic features, whereas VVN-related transformations produced greater feature displacement. This displacement was not necessarily detrimental to prediction, as subsequent z-score normalization improved most paired CT comparisons relative to VVN alone.

The modality-specific findings highlight important differences between CT and MRI. Whereas FK + VVN + z-score + ComBat achieved the highest CT performance, conventional isotropic resampling combined with ComBat performed best in MRI. Matched MRI configurations with and without VVN showed negligible AUC differences (0.0003--0.0006). This limited contribution of VVN may be related to the lower voxel-spacing heterogeneity of the MRI development cohort, as characterized in our previous study~\cite{corralfontecha2026physically}. These findings suggest that the potential benefit of voxel-volume normalization may depend on the degree of voxel-spacing heterogeneity within the imaging cohort, highlighting the importance of assessing geometric variability before selecting harmonization strategies.

Texture-family analyses further supported the methodological relevance of CHARMER. GLCM showed the highest selection frequency, GLRLM the highest proportion of statistically significant features, and GLDM the greatest stability under VVN-related transformations. Gradient-derived biomarkers also contributed substantially despite their lower stability. These findings are consistent with the sensitivity of neighbourhood-dependent descriptors to voxel geometry, interpolation and intensity representation.

External validation demonstrated substantial performance attenuation in both modalities. Nevertheless, the selected FK-based CT configuration retained a numerical advantage over its matched resampling-based comparator, although its absolute performance remained modest and comparable to native-HU alternatives. Differences in reference standards between the internal CT cohort, based on radiologist-assigned malignancy scores, and the histopathologically confirmed external cohort may have contributed to this attenuation. These findings emphasize the distinction between harmonization consistency and external predictive generalization.

Several limitations should be acknowledged. First, FK represents an experimental metadata-standardized representation rather than an established clinical preprocessing strategy. Second, comparisons involving the highest-performing configurations were exploratory and conditional on selection from observed held-out test performance. Third, external ComBat analyses were restricted by incomplete acquisition metadata, and predictive performance decreased substantially in independent cohorts. Further multicentre validation is therefore required. Fourth, CT and MRI differed in anatomical regions, disease populations, acquisition characteristics and predictive endpoints, preventing attribution of modality-specific findings exclusively to imaging physics. Fifth, alternative preprocessing orders were not systematically evaluated, and the absence of a standalone CT z-score configuration prevented complete separation of VVN and intensity-normalization effects. Finally, the analysis focused on handcrafted radiomic features; applicability to deep imaging biomarkers remains to be investigated.

In conclusion, CHARMER provides a structured framework for evaluating complementary physical and statistical harmonization strategies. In CT, FK + VVN + z-score consistently outperformed conventional resampling-based harmonization, with the highest internal performance achieved after ComBat. In MRI, isotropic resampling combined with ComBat performed best, with negligible additional predictive benefit from VVN. External performance attenuation emphasizes the need for independent validation. Radiomic harmonization should therefore be understood as a combination of interacting transformations whose effects depend on the complete preprocessing configuration, imaging modality and clinical task.

\section*{Acknowledgements}

The authors acknowledge the investigators and institutions
involved in the LIDC-IDRI and I-SPY2 initiatives for making
their imaging datasets available to the research community.

The authors also thank the developers and contributors of
the PyRadiomics project for providing the open-source framework
that supported the development and evaluation of the proposed
methodology.

\section*{Funding}

This research received no specific grant from any funding
agency in the public, commercial, or not-for-profit sectors.

\section*{Author contributions}

D.C.F. conceived and designed the study, developed the
methodology and software, performed the experiments and
statistical analyses, prepared the figures, and drafted
the manuscript.

J.M.B. and P.M.F.M. contributed to study conceptualization,
methodological development, validation, and manuscript revision.

L.S.M. contributed to clinical data curation, validation, and manuscript revision.

L.L.I. contributed to methodological development,
supervision, and manuscript revision.

J.A.V. contributed to methodological development,
supervision, and manuscript revision.

All authors reviewed and approved the final manuscript.

\section*{Data availability}

The internal imaging cohorts used in this study were obtained
from the publicly available LIDC-IDRI and I-SPY2 datasets.

The derived radiomic feature tables supporting this study
are publicly available through the CHARMER reproducibility
package (version 2.0.0), permanently archived on
Zenodo~\cite{corralfontecha2026charmer} at
\url{https://doi.org/10.5281/zenodo.22759616}.

The archived package includes 40 radiomic feature tables
covering the internal and external CT and MRI cohorts,
together with methodological documentation and downstream
analysis examples.

Institutional imaging data, segmentation masks, and
restricted clinical covariates from the external cohorts
are not publicly distributed because of institutional
data-access and patient-privacy restrictions.

\section*{Code availability}

The downstream analysis scripts and methodological documentation
supporting the CHARMER framework are publicly available in the archived reproducibility package at \url{https://doi.org/10.5281/zenodo.22759616}. The corresponding source repository is available at \url{https://github.com/davidcf8/physically-aware-radiomics-paper1}. The voxel-spacing-aware PyRadiomics implementation underlying the geometry-aware feature extraction methodology is available in a separate software reproducibility release at \url{https://doi.org/10.5281/zenodo.24972731}. The CHARMER release provides derived feature datasets and downstream analysis workflows. Complete reproduction of the external validation requires additional restricted institutional resources.

\section*{Ethics approval and consent to participate}

This retrospective study was approved for the institutional cohorts by the Clinical Research Ethics Committee of León (approval numbers 23155 and 23186), which waived the requirement for informed consent. The publicly available LIDC-IDRI and I-SPY2 datasets were accessed in accordance with their respective data-use conditions.

\section*{Competing interests}

The authors declare no competing interests.

\section*{Use of generative artificial intelligence}

During the preparation of this manuscript, the authors used
ChatGPT (OpenAI) to assist with language editing and manuscript
organization. All generated or modified content was subsequently
reviewed, verified, and edited by the authors, who take full
responsibility for the content of the publication.

\bibliographystyle{unsrtnat}
\bibliography{biblex}

\end{document}